\pdfoutput=1

\documentclass[11pt]{article}

\usepackage[margin=1in]{geometry}
\usepackage{amsmath, amssymb, amsthm}
\usepackage{mathtools}
\usepackage{dsfont}        %
\newcommand{\ind}{\mathds{1}}  %
\usepackage{bm}
\usepackage{setspace}
\usepackage{natbib}

\usepackage{graphicx}
\graphicspath{{figures/}}
\usepackage{booktabs}
\usepackage{enumitem}
\usepackage{algorithm}
\usepackage{algpseudocode}
\usepackage{comment}

\newcommand{\E}{\mathbb{E}}
\newcommand{\Prb}{\mathbb{P}}

\newcommand{\bx}{\bm{x}}
\newcommand{\br}{\bm{r}}
\newcommand{\bX}{\bm{X}}
\newcommand{\bz}{\bm{z}}
\newcommand{\bbeta}{\bm{\beta}}
\newcommand{\bgamma}{\bm{\gamma}}
\newcommand{\TN}{\mathcal{TN}}
\newcommand{\IG}{\mathrm{Inv\text{-}Gamma}}
\newcommand{\N}{\mathcal{N}}

\usepackage{xcolor}
\usepackage{hyperref}   %
\hypersetup{colorlinks=true, linkcolor=blue!60!black, citecolor=blue!60!black, urlcolor=blue!60!black}

\title{Bayesian 
Imputation for Conditional Average Treatment Effect\\
     Estimation  with Missing Binary Treatments}
\author{Joshua Lim\thanks{Corresponding author. Email: \texttt{josh.lim@duke.edu}} \qquad Jerome P. Reiter\\[4pt]
  {\normalsize Department of Statistical Science, Duke University, Durham, NC, USA}}
\date{}

\begin{document}
\maketitle

\begin{abstract}
In observational studies, sometimes  values of the treatment itself can be missing. 
This can complicate estimation of treatment effects, especially for subgroups defined by combinations of the covariates. We present a Bayesian model for estimating such 
heterogeneous treatment effects in the presence of missing treatments as well as missing outcomes and covariates. The model combines a flexible, Bayesian additive regression tree for the 
outcome surface with a probit propensity score model, along with a model for the missing covariates.  The Gibbs sampler  provides estimates with credible intervals that reflect uncertainty from both the observed and missing data; it also can be used to generate completed datasets for multiple imputation. 
Using repeated sampling simulations, we show  %
that the model can perform well relative to off-the-shelf applications of other procedures. 
We illustrate the model in an analysis of data from the National Longitudinal Survey of Youth.

\end{abstract}

\section{Introduction}
\label{sec:intro}

In observational studies, researchers often are interested in the effects of treatments on different subgroups of individuals.  
Identifying subgroups who benefit most from a treatment allows  clinicians, policymakers, and other decision-makers to design interventions to best serve the populations.  Indeed, there is a robust literature on estimating heterogeneous treatment effects, especially using flexible tree-based methods. For example, \citet{hill2011} fits a %
Bayesian additive regression tree \citep{chipman2010} to the response surface, using it to estimate differences in the response distributions in the two treatment arms. \citet{hahn2020} reparameterize the BART model into prognostic and treatment components to control regularization-induced confounding.  \citet{wager2018} and \citet{athey2019} develop a frequentist counterpart through causal and generalized random forests. 

 Often, estimation of  treatment effects in causal studies is complicated by the presence of 
missing data. As examples, an electronic health record could fail to record patient characteristics;
a patient could be lost to follow-up before their outcome is measured; or, survey respondents could fail to answer questions related to a policy intervention. 
Methods for causal inference in the presence of missing data  also are well-studied. For example, \citet{ding2018missing} review the correspondence between the two problems, noting that causal inference is itself a missing data problem in which at most one potential outcome per unit is observed. \citet{zhao2024covariate} study covariate adjustment in randomized experiments when outcomes and covariates are both incomplete. Within observational studies, \citet{dagostino2000propensity} estimate propensity scores when the covariates themselves are partially missing by conditioning on both observed data and missing indicators, and \citet{mitra2016propensity} compare approaches to estimating them after multiply imputing those covariates. \citet{xu2016sbart} impute missing covariates by applying BART to a sequence of univariate conditionals. 

However, there is scant 
literature on estimating causal effects when the treatment itself is missing. \citet{molinari2010missing} takes a partial identification approach, deriving sharp worst-case bounds on treatment effects that depend only on prior information about the distribution of the missing treatments.
\citet{chen2025misclassified} estimates propensity scores nonparametrically when the treatment indicator is misclassified.  Other authors utilize approaches based on multiple imputation, e.g., \cite{mitra2023latent} and \cite{feldman2025omit}. We review imputation strategies in Section \ref{sec:missing}. 

In this article, we present an algorithm for estimating heterogeneous treatment effects in the presence of missing treatments, outcomes, and covariates. The basic idea is to combine a flexible Bayesian nonparametric outcome model with a probit propensity score model for the missing treatments and a multivariate model for any missing covariates.  We estimate the model via  a Gibbs sampler, which provides posterior or multiple imputation inferences for the heterogeneous treatment effects.  We investigate the performance of the model in repeated sampling simulation studies, comparing it to several extant approaches in the literature.  We illustrate an application of the model to a causal question using data from the National Longitudinal Survey of Youth (NLSY).

The remainder of this article is organized as follows. In Section~\ref{sec:setup}, we review the causal
inference and missing data settings we work under. In Section~\ref{sec:bayes}, we introduce the model, including the choices for each component of the data likelihood and the Gibbs sampler.  %
We also offer some practical suggestions for fitting the model.
In Section~\ref{sec:sim}, we conduct a simulation study focusing on missing treatments. In Section~\ref{sec:semisyn}, we conduct a simulation study that adds missing outcomes and covariates. In Section~\ref{sec:nlsy}, we apply the Bayesian model on the NLSY data. Finally, in Section~\ref{sec:discussion}, we briefly summarize key findings.

\section{Setup and Background}
\label{sec:setup}

In developing the model, we utilize the potential outcomes framework  \citep{rubin1974} for binary treatments, which we review in Section \ref{sec:notation}.  We  review imputation-based approaches to handling missing treatments in Section \ref{sec:missing}.  

\subsection{Causal Framework and Notation}
\label{sec:notation}

 For $i = 1, \ldots, n$ units in a study population, let $\bx_i \in \mathbb{R}^p$ be a vector of $p$ covariates for unit $i$, and write
$\bx$ for a generic covariate value. %
 For $i = 1, \ldots, n$, let 
$y_i(1)$ be the outcome for unit $i$ when exposed to the treatment, and let $y_i(0)$ be the outcome for unit $i$ when exposed to the control. 
For $i=1, \dots, n$, let $w_i = 1$ if unit $i$ is assigned to treatment and $w_i=0$ if unit $i$ is assigned to control.
The observed outcome for any unit $i$ is $y_i = w_i y_i(1) + (1 - w_i) y_i(0)$. We assume the stable unit treatment value assumption \citep{rubin1980}, namely no interference between units and a single version of
each treatment, together with strong ignorability \citep{rosenbaum1983}. Thus, for $i = 1, \dots, n$, we have
\begin{equation}
  \{y_i(0), y_i(1)\} \perp w_i \mid \bx_i
  \qquad\text{and}\qquad
  0 < \Prb(w_i = 1 \mid \bx_i = \bx) < 1 .
\end{equation}

The target estimand is the %
conditional average treatment effect  (CATE), which describes how a treatment effect varies over some covariates. The CATE at any covariate value $\bx$ is given by
\begin{equation}
  \tau(\bx) = \E[y_i(1) - y_i(0) \mid \bx_i = \bx].
  \label{eq:cate}
\end{equation}

For each unit $i = 1, \dots, n$, we also define the propensity score, $e(\bx_i) = \Prb(w_i = 1 \mid \bx_i)$. Each $e(\bx_i)$ is the probability of receiving treatment given a unit's covariates \citep{rosenbaum1983}. In practice $e(\bx)$ is unknown and is estimated from the data,
typically by logistic or probit regression. Let the estimated propensity score for any unit $i$ be $\hat{e}(\bx_i)$.

\subsection{Imputation Approaches to Handling Missing Treatments}
\label{sec:missing}

In reviewing imputation approaches to dealing with missing treatments, it is convenient to consider  
settings in which only the treatment $w_i$ is missing; we extend to missing outcomes and covariates 
in Section~\ref{sec:bayes}. For $i=1, \dots, n$, let the treatment missingness indicator
$r_{w,i} = 1$ when $w_i$
is observed and $r_{w,i} = 0$ when $w_i$ is missing. For each unit $i$, we write $w_i^{\mathrm{obs}} = w_i$ 
when the unit's treatment value is recorded. We write 
$\bm{w}^{\mathrm{miss}}$
for the vector of unobserved treatments. 
In the setting where the outcome and covariates are fully observed, we suppose the 
 treatments are missing at random (MAR) \citep{rubin1976}, so that $p(r_{w,i} = 1 \mid \bx_i,y_i,w_i) = p(r_{w,i} = 1 \mid \bx_i,y_i)$. Equivalently, $r_{w,i} \perp w_i \mid \bx_i, y_i$, i.e., 
 the probability of observing a treatment depends only on the observed data.  When outcomes or covariates can be missing, we presume the missing treatments follow the itemwise conditionally independent nonresponse mechanism (ICIN) \citep{sadinle:reiter:icin}, which allows $r_{w,i} \perp w_i \mid \bx_i, y_i$ even if $(\bx_i, y_i)$ has missing values. 

One strategy for dealing with missing treatments  is to use multiple imputation
\citep{rubin1987}. The analyst fits predictive models to the observed data
and uses them to sample plausible draws of the missing values, creating $M$ completed datasets
$(D^{(1)}, \ldots, D^{(M)})$.
One widely used multiple imputation method in the MAR setting is multiple imputation by chained
equations (MICE) \citep{vanbuuren1999, vanbuuren2011}, in which the analyst specifies a
conditional model for each incomplete variable given all the others 
and cycles through them, repeatedly redrawing each variable's missing entries
from its  conditional model given the current set of completed values of the other variables.  In a setting with only missing treatments, this analyst would directly estimate $f(w_i | \bx_i, y_i)$, for example, via a binary regression of treatment on some linear predictor involving the covariates and outcome.

Another approach is to use outcome-assisted multiple imputation (OMIT) \citep{feldman2025omit}, in which the
analyst specifies the imputation model using  
$f(w_i | \bx_i, y_i) \propto f(y_i | \bx_i, w_i)f(w_i | \bx_i)$.
For example, if the outcome model is Gaussian  with estimated mean
$\hat\mu_t(\bx) = \hat\E[y_i \mid \bx_i = \bx, w_i = t]$,  where $t \in \{0, 1\}$, and estimated variance $\hat{\sigma}^2$, 
each missing $w_i$ is imputed from a Bernoulli distribution with probability  
\begin{equation}
  \hat{q}_i = \frac{
    \hat{e}_i  \phi\!\left(\frac{y_i - \hat\mu_1(\bx_i)}{\hat\sigma}\right)
  }{
    \hat{e}_i  \phi\!\left(\frac{y_i - \hat\mu_1(\bx_i)}{\hat\sigma}\right)
    + (1 - \hat{e}_i)  \phi\!\left(\frac{y_i - \hat\mu_0(\bx_i)}{\hat\sigma}\right)
  },
  \label{eq:omit_q}
\end{equation}
where $\phi$ is the standard normal density. %
\citet{feldman2025omit} impute missing treatments $M$ times using the same parameter values in  \eqref{eq:omit_q} in each draw.  The use of one set of parameter values is mainly for computational convenience.  \citet{feldman2025omit} do not consider missing outcomes and covariates, as we do here.

\section{Bayesian Estimation of Heterogeneous Treatment Effects with Missing Treatments}
\label{sec:bayes}

In this section, we describe a fully Bayesian modeling approach for estimating heterogeneous treatment effects in the presence of missing treatments, as well as possibly missing outcomes and covariates. 
The model estimation relies on a 
Gibbs sampler 
that passes through three main blocks, namely a draw of the parameters of a BART model for the outcome,  
a draw of missing treatments from a probability akin to \eqref{eq:omit_q} in the OMIT approach, and a draw of the parameters for a probit model for the treatments. When outcomes and covariates are missing, we include two additional blocks for outcome and covariate imputation. %
Considering these steps, we refer to the model and its estimation algorithm as BOPT (B for BART, O for OMIT, and PT for probit).

\subsection{Full Data Likelihood and Joint Posterior}
\label{sec:posterior}

For each unit $i$, let $r_{y,i} = 1$ when $y_i$ is observed and $r_{y,i}=0$
when it is missing. For
each covariate $j = 1, \dots, p$, let $r_{x,ij} = 1$ when $x_{ij}$ is observed
and $r_{x,ij} = 0$ when it is missing, and collect these in
$\br_{x,i} = (r_{x,i1}, \dots, r_{x,ip})$ for each unit $i=1, \dots, n$. Finally, for each unit $i$, let
$\br_i = (r_{w,i}, r_{y,i}, \br_{x,i})$ be the full vector of missingness
indicators for unit $i$.

In BOPT, we specify a model for all the data including the missingness indicators. For any unit $i$, the contribution to the complete-data likelihood is 
\begin{equation}
  p(y_i, w_i, \bx_i, \br_i \mid \theta, \bbeta, \phi, \psi)
  = \underbrace{f(y_i \mid \bx_i, w_i, \theta)}_{\text{outcome}}
   \underbrace{p(w_i \mid \bx_i, \bbeta)}_{\text{propensity}}
   \underbrace{p(\bx_i \mid \phi)}_{\text{covariate}}
   \underbrace{p(\br_i \mid \bx_i, y_i, w_i, \psi)}_{\text{missingness}}.
  \label{eq:full_factor}
\end{equation}
Here, $f(y_i \mid \bx_i, w_i, \theta)$ is the outcome model with
parameters $\theta$, $p(w_i \mid \bx_i, \bbeta)$ the propensity score model
with parameters $\bbeta$, $p(\bx_i \mid \phi)$ the covariate model with
parameters $\phi$, and $p(\br_i \mid \bx_i, y_i, w_i, \psi)$ the missingness model with
parameters $\psi$. We presume units are independent and the parameters for each model are distinct. The complete-data likelihood  over all $n$ units is 
\begin{equation}
  \mathcal{L}(\theta, \bbeta, \phi, \psi)
  = \prod_{i=1}^n f(y_i \mid \bx_i, w_i, \theta)
   \prod_{i=1}^n p(w_i \mid \bx_i, \bbeta)
   \prod_{i=1}^n p(\bx_i \mid \phi)
   \prod_{i=1}^n p(\br_i \mid \bx_i, y_i, w_i, \psi).
  \label{eq:full_lik}
\end{equation}
We presume that $\theta$, $\bbeta$, $\phi$, and $\psi$ are {\em a priori} independent with
prior distributions  
$p(\theta)$, $p(\bbeta)$, $p(\phi)$, and $p(\psi)$. In what follows, we specify the model for each component.

\subsection{BART as the Outcome Model}
\label{sec:bart_outcome}

BART 
is widely used 
to estimate heterogeneous treatment effects.
The model 
represents the response surface as a sum of $m$ regression trees, so that 
\begin{equation}
  y_i = \sum_{j=1}^m g\!\left(\bx_i, w_i; \mathcal{T}_j, \mathcal{L}_j\right)
        + \varepsilon_i,
  \qquad \varepsilon_i \sim \N(0, \sigma^2),
  \label{eq:sum_of_trees}
\end{equation}
where $\mathcal{T}_j$ denotes the structure of the $j$th tree, specifically its splitting
variables and cutpoints, and
$\mathcal{L}_j = \{\mu_{j1}, \ldots, \mu_{j b_j}\}$ are the values at its $b_j$
terminal nodes, where $j = 1,\dots,m$. The function $g(\bx, w; \mathcal{T}_j, \mathcal{L}_j)$ returns
the leaf value $\mu_{j\ell}$ of the terminal node into which $(\bx, w)$ falls,
so the fitted surface is
$\hat\mu(\bx, w) = \sum_{j=1}^m g(\bx, w; \mathcal{T}_j, \mathcal{L}_j)$.  

BART uses a prior distribution that deliberately keeps each
individual tree shallow, so that no single tree explains much of the response. 
Writing $\theta = \{(\mathcal{T}_j, \mathcal{L}_j)\}_{j=1}^m$ for
the collection of trees and leaf values, the prior factorizes across trees as
\begin{equation}
  p(\theta) = \prod_{j=1}^m p(\mathcal{T}_j)  p(\mathcal{L}_j \mid \mathcal{T}_j),
  \label{eq:bart_prior}
\end{equation}
with a branching process prior on tree structures and independent $\N(0, \sigma_\mu^2)$
priors on leaf values, where $\sigma_\mu^2 = (0.5)^2 / (k^2 m)$.

\subsection{Probit Regression as the Propensity Score Model}
\label{sec:probit}

In principle, any binary regression model can be used for the propensity scores.  We present the specification for a probit regression, so that  
\begin{equation}
  p(w_i = 1 \mid \bx_i, \bbeta) = \Phi\!\left(\bx_i^\top \bbeta\right),
  \qquad i = 1, \ldots, n,
  \label{eq:probit_model}
\end{equation}
where $\Phi$ is the standard normal distribution function. We add a leading one to $\bx_i$ so that $\bbeta \in \mathbb{R}^{p+1}$ contains an intercept. Equivalently, we can specify \eqref{eq:probit_model} via the latent-variable form of \citet{albert1993}, which sets $w_i = \ind\{z_i > 0\}$ with
$z_i \mid \bx_i, \bbeta \sim \N(\bx_i^\top \bbeta, 1)$. We use this
representation in the MCMC sampler for the models in the simulation studies and NLSY application.

For the prior distribution, we use 
\begin{equation}
  \bbeta \sim \N\!\left(\bm{0},\; \Sigma_\beta\right),
  \qquad \Sigma_\beta = c_\beta I_{p+1}.
  \label{eq:probit_prior}
\end{equation}
In the models in the simulations and applications, we set $c_\beta = 10$, which is weakly informative on the standardized
covariate scale. This prior is conjugate given the latent $z_i$.

\subsection{Covariate Model} 
\label{sec:covariate_model}

We specify $p(\bx_i \mid \phi)$ as a joint distribution factorized as a product of conditional distributions.  
Suppose we fix an ordering of the covariates, %
for example, based on ease of conditional model specification or in increasing order of missingness. We put any covariates that are fully observed as the first elements in the ordering. We then factorize the joint distribution  as  
\begin{equation}
p\!\left(\bx_i \mid \phi \right)
  \;=\; \prod_{j =1}^p 
        p\!\left(x_{ij} \mid \bx_{i, \prec j}, \phi_j\right),
  \qquad
  \bx_{i, \prec j} \;=\;
 \{x_{ij'} : j' < j\},
  \label{eq:cov_joint}
\end{equation}
so that each covariate is modeled given every fully observed covariate and the incomplete covariates that precede it. 
The sequential factorization follows \citet{xu2016sbart}, who impute
missing covariates through the same kind of chain of univariate conditionals,
each modeled with BART. 

Many models are possible for each covariate; in our simulations we use
normal linear regressions for continuous covariates and probit regressions for
binary ones. Specifically, 
for any continuous covariate $x_j$, we use a
linear regression on its predecessors,
$x_{ij} \mid \bx_{i, \prec j} \sim \N(\bm{u}_{i, \prec j}^\top \bgamma_j, s_j^2)$
with $\bm{u}_{i, \prec j} = (1, \bx_{i, \prec j}^\top)^\top$, under a conjugate
normal--inverse-gamma prior, so $(\bgamma_j, s_j^2)$ is drawn in closed form.
For any binary covariate, we use a probit regression on its predecessors and draw
its coefficients by the Albert--Chib augmentation described in Section~\ref{sec:probit}. 

\subsection{Missingness Indicator Models}
\label{sec:missingness_models}
The last factor of \eqref{eq:full_factor}, $p(\br_i \mid \bx_i, y_i, w_i, \psi)$, is a model for the missingness indicators. We suggest using ICIN specifications.  Here, the missingness indicator for any variable $j$ can depend on all other study variables, i.e., $\bx$, $y$, and $w$, except for the corresponding variable $j$. For example, we can specify a probit model for $r_{x,ij}$ where the linear predictor includes terms for $y_i$, $w_i$, and all covariates other than $x_{ij}$. Let $\bx_{i(-j)} = (x_{i1}, \dots, x_{i(j-1)}, x_{i(j+1)}, \dots, x_{ip})$. Then, we have 
\begin{equation}
p(\br_i \mid \bx_i, y_i, w_i, \psi) = p(r_{y,i} \mid \bx_{i}, w_i, \psi_y)p(r_{w,i} \mid \bx_{i}, y_i, \psi_w)\prod_{j=1}^p  p(r_{x,ij} \mid \bx_{i(-j)}, y_i, w_i, \psi_j). \label{eq:ICINr}
\end{equation}
This model is identifiable per the results in \citet{sadinle:reiter:icin}. One also could include functions of the other missingness indicator variables in the models; however, we follow other applications of ICIN modeling \citep[e.g., ][]{akande, tang} and do not do so to reduce computational overhead.  Additionally, it is not necessary to include missingness indicator models in \eqref{eq:ICINr} for variables with no missing values.

For purposes of illustrating BOPT in the repeated sampling simulations, it is computationally expedient to presume (correctly) that missingness across all variables is MAR,  
 depending only on observed data. In this case, the MCMC sampler uses only the first three factors of \eqref{eq:full_factor}. In the analyses of the NLSY data in  Section~\ref{sec:nlsy}, we include probit regressions for the missingness indicators. %

\subsection{The BOPT Sampler}
\label{sec:three_block}

The Bayesian specification admits a data augmentation Gibbs sampler \citep{tanner1987} treating
the missing values as auxiliary variables.
In this section, we describe the sampler in detail. Throughout, a superscript $(s)$ denotes the value of a quantity at sweep $s$ of the sampler, and $\hat\mu^{(s)}$ is the surface $\hat\mu$ of Section~\ref{sec:bart_outcome} evaluated at the trees and leaf values $\{(\mathcal{T}_j^{(s)}, \mathcal{L}_j^{(s)})\}_{j=1}^m$.  We  define $\mathcal{O} = \{i : r_{w,i} = 1\}$ and 
$\mathcal{M} = \{i : r_{w,i} = 0\}$ as the sets of units with observed and missing treatments, respectively.   We let 
$\mathcal{M}_{y} = \{i : r_{y,i} = 0\}$ index the units with a missing 
outcome. For 
$j=1, \dots, p$, we let
$\mathcal{M}_{x_j} = \{i : r_{x,ij} = 0\}$ index the units missing covariate $x_j$. Finally, we let   
$\mathcal{J} = \{j : \mathcal{M}_{x_j} \neq \emptyset\}$ be the set of covariates that carry any missingness at all, and $\mathcal{M}_x = \bigcup_{j} \mathcal{M}_{x_j}$ the units missing any covariate.

For any unit $i \in \mathcal{M}$, let $t_i \in \{0, 1\}$ be an imputation of the unit's missing $w_i$.   We define the completed-data treatment variable $t_i^* = 
w_i^{\mathrm{obs}}$ when $r_{w,i} = 1$ and
$t_i^* = t_i$  when
  $r_{w,i} = 0$.  There is a  distinction between $w_i$ and $t_i^*$.
Each $w_i$ is the treatment the unit actually received, which is a fixed feature of the study and determined for every unit whether we
observe it or not. It is the quantity needed to compute the CATE in  \eqref{eq:cate}. By contrast,
$t_i^*$ is a guess at the unit's true treatment.  It can and generally does change values in  the Gibbs sampling algorithm. The sampler evaluates the outcome and propensity models of Sections~\ref{sec:bart_outcome} and~\ref{sec:probit} using $t_i^*$ in place of $w_i$.

We provide full mathematical details for the sampler used in the simulation studies. In these simulations, we ignore the models for the missingness indicators since all values are MAR.  We also outline the modifications needed to account for ICIN specifications of the missingness indicators. 

\paragraph{Block 1: BART sweep.}
We closely follow the backfitting MCMC algorithm described in
\citet{chipman2010} to update the BART parameters. For $j = 1, \ldots, m$, compute partial residuals $\rho_{ij} = y_i^{(s-1)} - \sum_{k \neq j} g(\bx_i^{(s-1)}, t_i^{*(s-1)}; \mathcal{T}_k, \mathcal{L}_k)$.
Propose tree structure $\mathcal{T}_j^*$ via GROW, PRUNE, CHANGE or SWAP, drawn
with probabilities $0.25$, $0.25$, $0.40$ and $0.10$ respectively, and accept
with probability $\min(1, A)$ where
\begin{equation}
  A = \frac{p(\mathcal{T}_j^*)}{p(\mathcal{T}_j)}
     \frac{q(\mathcal{T}_j \mid \mathcal{T}_j^*)}{q(\mathcal{T}_j^* \mid \mathcal{T}_j)}
     \frac{p(\{\rho_{ij}\} \mid \mathcal{T}_j^*, \sigma^{2(s-1)})}{p(\{\rho_{ij}\} \mid \mathcal{T}_j, \sigma^{2(s-1)})},
  \label{eq:mh_ratio}
\end{equation}
with integrated likelihood
\begin{equation}
  p\!\left(\{\rho_{ij}\}_{i \in \mathcal{I}_\ell} \mid \mathcal{T}_j, \sigma^{2(s-1)}\right)
  \propto
  \left(\frac{\sigma^{2(s-1)}}{\sigma^{2(s-1)} + n_\ell \sigma_\mu^2}\right)^{1/2}
  \exp\!\left(
    \frac{n_\ell^2 \sigma_\mu^2 \bar{\rho}_\ell^2}{2\sigma^{2(s-1)}(\sigma^{2(s-1)} + n_\ell \sigma_\mu^2)}
  \right),
  \label{eq:int_lik}
\end{equation}
where $\mathcal{I}_\ell$ is the set of the $n_\ell$ units in leaf $\ell$ of tree $j$ and $\bar\rho_\ell$ is the mean of their partial residuals.
Draw leaf values from 
\begin{equation}
  \mu_{j\ell}^{(s)} \sim \N\!\left(
    \frac{n_\ell \bar{\rho}_\ell \sigma_\mu^2}{\sigma^{2(s-1)} + n_\ell \sigma_\mu^2},\;
    \frac{\sigma^{2(s-1)} \sigma_\mu^2}{\sigma^{2(s-1)} + n_\ell \sigma_\mu^2}
  \right).
  \label{eq:leaf_post}
\end{equation}
Draw the residual variance from
\begin{equation}
  \sigma^{2(s)} \sim \IG\!\left(\frac{\nu + n}{2},\; \frac{\nu\lambda + \sum_i e_i^2}{2}\right),
  \quad e_i = y_i^{(s-1)} - \hat\mu^{(s)}(\bx_i^{(s-1)}, t_i^{*(s-1)}).
  \label{eq:sigma_post}
\end{equation}

\paragraph{Block 2: outcome augmentation.}
For each $i \in \mathcal{M}_{y}$, draw
\begin{equation}
y_i^{(s)} \sim \N(\hat\mu^{(s)}(\bx_i^{(s-1)}, t_i^{*(s-1)}), \sigma^{2(s)}) 
\label{eq:ymodel}
\end{equation}
from the surface just updated in Block~1, and push the completed response back into the
sampler. The block is skipped when $\mathcal{M}_{y} = \emptyset$.

When the missingness indicator models include the outcome variable in the linear predictor, we have to multiply the normal density in \eqref{eq:ymodel} by $p(\br_i \mid \bx_i^{(s-1)}, y_i, t_i^{*(s-1)}, \psi^{(s-1)})$ in \eqref{eq:ICINr} evaluated at 
$y_i^{(s)}$. This results in a density that is no longer normally distributed. We therefore use a Metropolis--Hastings step with 
\eqref{eq:ymodel} as a proposal. The acceptance ratio is the ratio of the values of $p(\br_i \mid \bx_i^{(s-1)}, y_i, t_i^{*(s-1)}, \psi^{(s-1)})$  computed at the proposed value $y_i^{(s)}$ and current value $y_i^{(s-1)}$.

\paragraph{Block 3: covariate augmentation.}
Following the order fixed by \eqref{eq:cov_joint}, update the set of parameters  $\phi_j^{(s)}$  sequentially for each $x_j$ using the data in the current completed matrix. For the  linear and probit regressions used here, these updates are made using standard techniques for sampling from full conditionals \citep[see, e.g., ][]{hoff2009, gelman2013bda}. We do not repeat them here (although  Block 5 describes the steps of a probit update for $t_i^{*(s)}$). 

After updating the parameters, draw new values of the missing covariates for the units in each $\mathcal{M}_{x_j}$. Under the BART outcome model and the probit propensity model, the full
conditional for a missing covariate is
\begin{equation}
  \begin{split}
  p(x_{ij}^{(s)} \mid \cdot) \;\propto\;&
  \phi\!\left(\frac{y_i^{(s)} - \hat\mu^{(s)}(\bx_i^{(s,j)}, t_i^{*(s-1)})}{\sigma^{(s)}}\right)
   \Phi\!\left((2t_i^{*(s-1)} - 1)\,\bx_i^{(s,j)\top} \bbeta^{(s-1)}\right)\\
  &\times p\!\left(x_{ij}^{(s)} \mid \bx_{i, \prec j}^{(s)}, \phi_j^{(s)}\right)
  \prod_{k \in \mathcal{J},\, k \succ j} p\!\left(x_{ik}^{(s-1)} \mid \bx_{i, \prec k}^{(s,j)}, \phi_k^{(s)}\right),
  \end{split}
  \label{eq:cond_x_bart}
\end{equation}
where
$\bx_i^{(s,j)} = (\bx_{i,\prec j}^{(s)}, x_{ij}^{(s)}, \bx_{i,\succ j}^{(s-1)})$
is unit $i$'s covariate vector during the update of column $j$. This includes the columns
before $j$ in the ordering already redrawn in sweep $s$, the columns after it
still at their values from sweep $s-1$, and fully observed columns
unchanged. The last product in \eqref{eq:cond_x_bart} runs over the incomplete covariates that follow $x_j$ in the ordering with models including $x_{ij}$; $\bx_{i,\prec k}^{(s,j)}$ is the part of $\bx_i^{(s,j)}$ that precedes $x_k$. The product is empty when $x_j$ is last.

When $x_j$ is binary,
\eqref{eq:cond_x_bart} is evaluated at both points and normalized, resulting in a Bernoulli draw.
When
$x_j$ is continuous, no closed form is available because $\hat\mu^{(s)}$ is a
step function in $x_j$. We therefore use Metropolis--Hastings sampling with an
independence proposal drawn from the covariate model itself,
$x_{ij}^{\mathrm{prop}} \sim p(x_{ij} \mid \bx_{i, \prec j}^{(s)}, \phi_j^{(s)})$, so
that the proposal density cancels against the third factor of
\eqref{eq:cond_x_bart}. 

When including missingness indicators in \eqref{eq:full_lik}, we multiply the kernel in \eqref{eq:cond_x_bart} by the response probabilities in \eqref{eq:ICINr} that include $x_j$ as a predictor.  When $x_j$ is binary, we normalize the density by summing over the cases where $x_{ij}^{(s)}=1$ and $x_{ij}^{(s)}=0$.  When $x_j$ is continuous, we include these multiplicative terms in the numerator and denominator of the acceptance ratio, evaluating the former at the proposed update of the missing $x_{ij}$ and the latter at $x_{ij}^{(s-1)}$.

We also recompute the probit
posterior covariance $\bar{V}^{(s)} = (\Sigma_\beta^{-1} + \bX^{(s)\top}\bX^{(s)})^{-1}$ used in
Block~5, where $\bX^{(s)}$ is the $n \times (p+1)$ matrix whose $i$th row is $\bx_i^{(s)\top}$. When no
covariate is incomplete, $\mathcal{J}$ is empty and the block is skipped.

\paragraph{Block 4: OMIT step.}

Under the BART model in \eqref{eq:sum_of_trees}, the outcome likelihood at sweep $s$ is a normal density with mean $\hat\mu^{(s)}(\bx_i, t)$ and standard deviation $\sigma^{(s)}$, which yields 
\begin{equation}
  q_i^{(s)} = \frac{
    \phi\!\left(\frac{y_i^{(s)} - \hat\mu^{(s)}(\bx_i^{(s)}, 1)}{\sigma^{(s)}}\right)
     \Phi(\bx_i^{(s)\top} \bbeta^{(s-1)})
  }{
    \phi\!\left(\frac{y_i^{(s)} - \hat\mu^{(s)}(\bx_i^{(s)}, 1)}{\sigma^{(s)}}\right)
     \Phi(\bx_i^{(s)\top} \bbeta^{(s-1)})
    + \phi\!\left(\frac{y_i^{(s)} - \hat\mu^{(s)}(\bx_i^{(s)}, 0)}{\sigma^{(s)}}\right)
     \Phi(-\bx_i^{(s)\top} \bbeta^{(s-1)})
  }.
  \label{eq:q_bart}
\end{equation}
For each $i \in \mathcal{M}$, we draw $t_i^{*(s)} \sim \mathrm{Bernoulli}(q_i^{(s)})$
using \eqref{eq:q_bart} and set $t_i^{*(s)} = w_i^{\mathrm{obs}}$ for $i \in \mathcal{O}$.

When the missingness indicator models include $w_i$, we multiply the terms in  \eqref{eq:q_bart} with $t = 1$ and $t = 0$ by \eqref{eq:ICINr} evaluated at $w_i = 1$ and $w_i = 0$, respectively.

\paragraph{Block 5: Probit update (Albert--Chib).}
For all $i$, draw latent variables
\begin{equation}
  z_i^{(s)} \mid t_i^{*(s)}, \bbeta^{(s-1)} \sim
  \begin{cases}
    \TN(\bx_i^{(s)\top} \bbeta^{(s-1)}, 1;\; (0,\infty)) & t_i^{*(s)} = 1, \\
    \TN(\bx_i^{(s)\top} \bbeta^{(s-1)}, 1;\; (-\infty,0)) & t_i^{*(s)} = 0.
  \end{cases}
  \label{eq:z_update}
\end{equation}
Draw the 
coefficients from 
\begin{equation}
  \bbeta^{(s)} \sim \N\!\left(\bar{V}^{(s)}\bX^{(s)\top}\bz^{(s)},\; \bar{V}^{(s)}\right),
  \quad \bar{V}^{(s)} = (\Sigma_\beta^{-1} + \bX^{(s)\top}\bX^{(s)})^{-1}.
  \label{eq:beta_post}
\end{equation}
This ends the sampler under the MAR assumption.  

When including $p(\br_i \mid \bx_i, y_i, w_i, \psi)$ in \eqref{eq:full_lik} under the ICIN assumption, we add a final block to update $\psi$. For each missingness indicator model, we draw latent variables and coefficients as in \eqref{eq:z_update} and \eqref{eq:beta_post}, with that indicator in place of $t_i^{*(s)}$ and the predictors in that model, evaluated at the current completed data, in place of $\bx_i^{(s)}$. 

Once the sampler has run to apparent convergence, analysts can use the MCMC draws for posterior inference about CATEs.  Specifically, suppose the analyst seeks to estimate the CATE at some covariate value $\bx_0$.
At each of the $S$ post-burn-in
iterations, the analyst evaluates counterfactuals by tree traversal, computing 
\begin{equation}
  \hat\tau^{(s)}(\bx_0)
  = \hat\mu^{(s)}(\bx_0, 1) - \hat\mu^{(s)}(\bx_0, 0).
  \label{eq:cate_iter}
\end{equation}
The analyst obtains the posterior mean and empirical quantile credible intervals using 
\begin{align}
  \hat\tau(\bx_0) &= \frac{1}{S}\sum_{s=1}^S \hat\tau^{(s)}(\bx_0),
  \label{eq:cate_mean} \\
  \mathrm{CI}_{95\%}(\bx_0) &= \left[
    \mathrm{q}_{0.025}\{\hat\tau^{(s)}(\bx_0)\}_{s=1}^S,\;
    \mathrm{q}_{0.975}\{\hat\tau^{(s)}(\bx_0)\}_{s=1}^S
  \right].
  \label{eq:ci}
\end{align}

\begin{algorithm}[t]
\caption{BOPT: Gibbs sampler for missing treatments, outcomes and covariates under MAR}
\label{alg:full}
\begin{algorithmic}[1]
\State \textbf{Initialize:} draw $t^{*(0)}$ from the sharpened probabilities
  \eqref{eq:init_draw}; impute $y_i^{(0)}$ for $i \in \mathcal{M}_{y}$ and
  $x_{ij}^{(0)}$ for $i \in \mathcal{M}_{x}$ from complete-case fits.
\State Run $B$ BART-only burn-in sweeps.
\For{$s = 1, 2, \ldots, B_{\mathrm{Gibbs}} + S$}
  \State \textbf{[Block 1]} BART sweep via
    \eqref{eq:mh_ratio}--\eqref{eq:sigma_post} \Comment{chain continuation}
  \State \textbf{[Block 2]} \textbf{for} $i \in \mathcal{M}_{y}$: draw
    $y_i^{(s)} \sim \N(\hat\mu^{(s)}(\bx_i^{(s-1)}, t_i^{*(s-1)}), \sigma^{2(s)})$
    \Comment{no-op if $\mathcal{M}_{y} = \emptyset$}
  \State \textbf{[Block 3]} update the covariate model $\phi^{(s)}$;
    \textbf{for} $i \in \mathcal{M}_{x}$: draw
    $x_{ij}^{(s)}$ from \eqref{eq:cond_x_bart}, exactly if $x_j$ is binary and
    by Metropolis--Hastings otherwise
    \Comment{no-op if $\mathcal{M}_{x} = \emptyset$}
  \State \textbf{[Block 4]} OMIT step via \eqref{eq:q_bart}; draw $t^{*(s)}$
    for $i \in \mathcal{M}$
  \State \textbf{[Block 5]} draw $\bz^{(s)}$ via \eqref{eq:z_update};
    draw $\bbeta^{(s)}$ via \eqref{eq:beta_post}
  \If{$s > B_{\mathrm{Gibbs}}$}
    \State Evaluate $\hat\tau^{(s)}(\bx_0)$ via \eqref{eq:cate_iter}
  \EndIf
\EndFor
\State \Return $\hat\tau(\bx_0)$ and $\mathrm{CI}_{95\%}(\bx_0)$ via
  \eqref{eq:cate_mean}--\eqref{eq:ci}.
\end{algorithmic}
\end{algorithm}

\subsection{Initialization}
\label{sec:init}

To improve the mixing of the sampler, 
we recommend  the following
initialization strategy.
First, 
fit BART separately to
the treated and control complete cases, obtaining posterior mean surfaces $\hat\mu_1^{(0)}(\bx)$ and
$\hat\mu_0^{(0)}(\bx)$. Set $\hat\sigma^{(0)}$ to the average of the posterior draws of the residual standard deviation $\sigma$ from the two fits, and fit the probit propensity model to the complete cases to
obtain $\hat{e}^{(0)}(\bx)$. Substituting these, evaluated at $\bx_i$, into \eqref{eq:omit_q} gives an
initial 
probability $\hat{q}_i^{(0)}$ for each unit $i \in \mathcal{M}$, which we clip to $[0.05, 0.95]$. Draw initial values of $t_i^{*(0)}$ for $i \in \mathcal{M}$ from 
\begin{equation}
  t_i^{*(0)} \sim \mathrm{Bernoulli}\!\left(
    \min\{\max\{\hat{q}_i^{(0)}, 0.05\}, 0.95\}\right),
  \qquad i \in \mathcal{M}.
  \label{eq:init_draw}
\end{equation}
The clipping applies at the initialization only; the chain itself runs
\eqref{eq:q_bart} without clipping. The purpose of clipping is to prevent the very first draw from
being deterministic for any unit, so that the starting configuration does not commit entirely to the complete-case fits. Each missing unit has at least a $5\%$ chance of starting in either arm. 

\section{Simulations with Missing Treatments Only}
\label{sec:sim}

To facilitate comparisons of BOPT with extant imputation methods for handling missing treatments, we first simulate a setting in which both the outcome and covariates are fully observed with just the treatment missing.  
Section~\ref{sec:dgp} describes the setup of the data generating process. Section~\ref{sec:methods} describes other methods we use for comparisons.  Section~\ref{sec:results_bart} presents the results and compares BOPT
to these other methods.   

\subsection{Data Generating Process}
\label{sec:dgp}

We adopt the data-generating process used by \citet{feldman2025omit} in their simulations of the OMIT procedure. %
For $i = 1, \ldots, n$ with $n = 500$, we set 
\begin{align}
  \bx_i &\sim \N_{10}(\bm{0}, \Sigma), \qquad \Sigma_{jk} = 0.4^{|j-k|},
    \label{eq:dgp_x} \\
  w_i \mid \bx_i &\sim \mathrm{Bernoulli}\!\left(\Phi(\alpha_t + 0.35 x_{i2})\right),
    \label{eq:dgp_w} \\
  y_i \mid w_i, \bx_i &\sim \N\!\left(1 + x_{i1} + x_{i2}^2 + \tau(\bx_i) w_i,\;
    \sigma^2\right), \label{eq:dgp_y} \\
  r_{w,i} \mid \bx_i, y_i &\sim \mathrm{Bernoulli}\!\left(\Phi(\alpha_r
    - 0.75 x_{i2} - 0.1 \widetilde{y}_i)\right), \label{eq:dgp_r}
\end{align}
where $\tau(\bx) = 1 + (\beta_\tau - 1) x_2^2$ is the CATE,
$\widetilde{y}$ denotes the standardized outcome, and the intercepts
$\alpha_t = \Phi^{-1}(0.4)$ and $\alpha_r = \Phi^{-1}(0.7)$ calibrate the
design to approximately 40\% treated cases and approximately 30\% missing treatments. We
set $\beta_\tau = 4$ and $\sigma = 1$; $\beta_\tau$ is a scalar governing
effect heterogeneity, distinct from the probit coefficient vector $\bbeta$ of
Section~\ref{sec:probit}. 

To evaluate each method's performance, we draw a test set of 
$n_{\mathrm{test}} = 500$ covariate vectors
$(\bx_1^{\mathrm{test}}, \dots, \bx_{n_{\mathrm{test}}}^{\mathrm{test}})$
and hold it fixed across replicates. Because the data generating process is
known, the true effect at each test point,
$\tau(\bx_k^{\mathrm{test}}) = 1 + (\beta_\tau - 1)(x^{\mathrm{test}}_{k2})^2$,
is available exactly and does not have to be estimated. Over
 $n_{\mathrm{rep}} = 1{,}000$ replicates, we compare each method's estimate 
$\hat\tau^{(b)}(\bx_k^{\mathrm{test}})$ from replicate $b$, where $b=1, \dots, n_{\mathrm{rep}}$, to that truth, computing the mean squared error,
\begin{equation}
  \mathrm{MSE}^{(b)}
  = \frac{1}{n_{\mathrm{test}}}\sum_{k=1}^{n_{\mathrm{test}}}
    \left\{\hat\tau^{(b)}(\bx_k^{\mathrm{test}})
           - \tau(\bx_k^{\mathrm{test}})\right\}^2.
  \label{eq:mse}
\end{equation}
We report the average and Monte Carlo standard errors of $\mathrm{MSE}^{(b)}$ across the $n_{\mathrm{rep}}$ replicates.
We compute the coverage rate for each method, defined as the
proportion of test points whose true effect falls inside the method's nominal $95\%$ interval, i.e., 
\begin{equation}
  \mathrm{Cov}^{(b)}
  = \frac{1}{n_{\mathrm{test}}}\sum_{k=1}^{n_{\mathrm{test}}}
    \ind\!\left\{\tau(\bx_k^{\mathrm{test}}) \in
      \mathrm{CI}^{(b)}_{95\%}(\bx_k^{\mathrm{test}})\right\},
  \label{eq:coverage}
\end{equation}
averaged over the $n_{\mathrm{rep}}$ replicates. For methods using posterior inferences, the interval is the
empirical $2.5$ to $97.5$ percentiles of the post-burn-in draws as in 
\eqref{eq:ci}.  For the multiple-imputation methods, the
interval is based on combining the $M$ completed-data analyses with Rubin's
rules \citep{rubin1987}.

\subsection{Comparison Methods}
\label{sec:methods}

We consider several methods as benchmarks for the performance of BOPT.
First, we establish how well BART would do if none of the $n$ training cases had missing treatment values. We call this baseline   
``Oracle:BART.'' We run Oracle:BART for as long as BOPT 
so that the two differ only in whether treatments are missing. 
Second, we conduct a complete case analysis by dropping all rows with
missing treatments, leaving roughly
$350$ of the $500$ units available for analysis, and fit a BART outcome model using these cases. 
Third, we perform multiple imputation by imputing all of the missing treatments. We then fit a BART outcome model using each completed dataset and pool the estimates for any individual CATE using Rubin's rules.  
As the imputation engine, we implement a MICE-style imputation using the \texttt{mice} package in R \citep{vanbuuren2011} that uses a random
forest as the conditional model for the treatment, with both the covariates
and the outcome as predictors. Since only the treatment is subject to missingness, the chained-equations cycle reduces to a single conditional model.  We call this  method ``MICE:rf.'' 
Fourth, we 
use  
the OMIT procedure of \citet{feldman2025omit}. Here, we estimate an outcome model and a propensity score model once on the complete cases, using the estimated parameters to draw the imputations of missing treatments
\citep{feldman2025omit}. The
propensity score model is a probit regression of the treatment on $x_2$, so that it uses the correct model specification in 
\eqref{eq:dgp_w}.  
The outcome model is a BART model estimated separately within each treatment arm of the
complete cases,  setting $\hat\sigma$ to the average of the posterior draws of the residual standard deviation $\sigma$ from the two fits.  We call this  method OMIT:BART. Both OMIT:BART and MICE:rf  use $M = 20$ completed datasets for multiple imputation inference.

 The BART models used for the complete case analysis, OMIT:BART, and the MICE:rf analysis 
all are based on $m = 200$ trees after a burn-in of  
$200$ sweeps. 
We run BOPT using Algorithm~\ref{alg:full}, initialized as in
Section~\ref{sec:init}.
Since $\mathcal{M}_{y}$ and
$\mathcal{M}_{x}$ are empty,  the sampler uses Blocks 1, 4 and 5 only. 
We use $1{,}200$ burn-in sweeps and run the MCMC sampler an additional $20{,}000$ draws for full posterior inference. We run the sampler for BOPT longer because it carries the uncertainty about every missing value in a single chain, whose successive draws of the missing treatments and the trees are correlated.

The initialization of
Section~\ref{sec:init} is an important first step. We examined starting the chain for BOPT by drawing each missing treatment using the estimated propensity score alone, i.e., without using the outcome model. With this initialization, the chains sometimes got stuck in a low-mass region of the parameter space. In our simulation study, this happened in about $6\%$ of replicates, resulting in errors in the CATE estimates more
than ten times the errors from Oracle:BART. When we instead initialize the chains using \eqref{eq:omit_q}, that rate reduces to
$1\%$. Appendix~\ref{app:init} gives the details. 

\subsection{Results}
\label{sec:results_bart}

\begin{table}[t]
\centering
\small
\caption{Results of simulation with missing treatments only.  Entries under MSE are the mean squared errors $\pm$ 2 Monte Carlo standard errors. Entries under Coverage \% are the percentages of 95\% intervals that cover the true treatment effects. Results based on $1{,}000$ replicates.}
\label{tab:results_bart}
\begin{tabular}{lcc}
\toprule
Method & MSE & Coverage\ (\%) \\
\midrule
Oracle:BART 
  & $2.11 \pm 0.05$ & $95.1$ \\
BOPT
  & $2.54 \pm 0.16$ & $95.1$ \\
OMIT:BART
  & $2.80 \pm 0.07$ & $96.0$ \\
MICE:rf
  & $9.69 \pm 0.11$ & $87.6$ \\
Complete Case
  & $7.05 \pm 0.11$ & $79.4$ \\
\bottomrule
\end{tabular}
\end{table}

Table~\ref{tab:results_bart} displays the averages of the MSEs in \eqref{eq:mse} and the empirical coverage rates in \eqref{eq:coverage} over the $1{,}000$ simulation runs 
for each method described in Section \ref{sec:methods}. 
Oracle:BART achieves an MSE of $2.11 \pm 0.05$ and coverage rate of
$95.1\%$. The complete
case analysis is substantially inferior, with an MSE of $7.05 \pm 0.11$ and
a coverage rate of $79.4\%$. 
MICE:rf is also ineffective with an MSE 
at $9.69 \pm 0.11$. The OMIT:BART method is considerably more accurate with an MSE of
$2.80 \pm 0.07$ and an empirical coverage rate of 96\%. 
BOPT attains the smallest MSE (other than Oracle:BART) at $2.54 \pm 0.16$ with an empirical coverage rate of 95\%. A two-tailed, matched-pairs $t$-test over the $1{,}000$ replicates rejects the
hypothesis of no difference between OMIT:BART and BOPT 
($95\%$ confidence interval for the average difference is $0.11$ to $0.41$),
and BOPT has the smaller MSE$^{(b)}$ in $71\%$ of replicates. Notably, in a few replicates, the MCMC sampler for BOPT gets stuck in a mode in which the estimated effects are shrunk to zero. In these replicates, the MSE is increased; this accounts for the larger Monte Carlo standard error of BOPT compared to OMIT:BART. It is possible to identify  these rogue replicates using MCMC diagnostics, as we discuss in Appendix~\ref{app:init}.  

Figure~\ref{fig:surface_sim} displays the true CATE surface 
for $x_2$ between $-2.4$ and $2.4$ with
every other covariate held at zero, along with the estimated surfaces of 
Oracle:BART, the complete case analysis, OMIT:BART and BOPT. According to
\eqref{eq:dgp_r}, missing treatments correspond to large values of the covariate: the
probability that a treatment is observed falls from $0.99$ at $x_2 = -2.4$ to
$0.10$ at $x_2 = 2.4$. All methods capture the CATE surface near the center. For $x_2 < -1.8$, where treatments are observed but units are few and rarely treated (e.g., the probability of treatment is $0.17$ at $x_2 = -2$), every method estimates treatment effects 
between $7$ and $10$.
As treatments go missing at larger values of $x_2$, the estimated surfaces pull away from the true values of the treatment effects.
BOPT stays close to Oracle:BART across the range, reaching $14.1$ at $x_2 = 2.4$ against $14.3$ for Oracle:BART. The complete case analysis flattens to roughly $6$, and OMIT:BART is around $11$.
The true effect is around $18$.  

\begin{figure}[t]
\centering
\includegraphics[width=\textwidth]{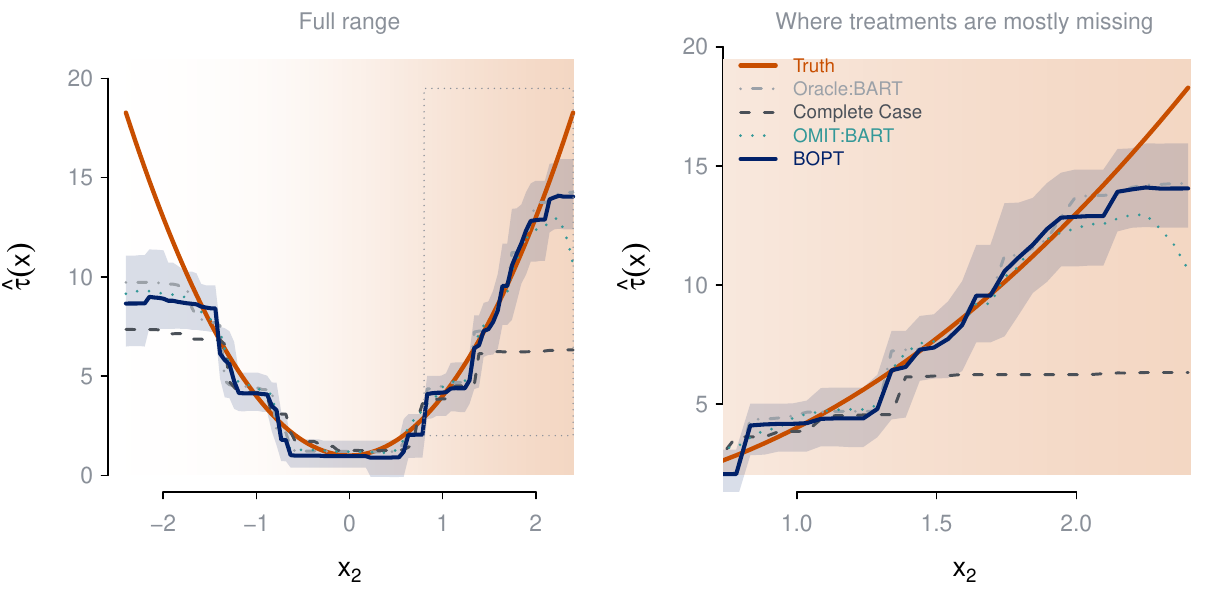}
\caption{Estimated CATE surfaces for one replicate of the simulation with only missing treatments. 
The  replicate is 
the one with all MSEs 
closest to their medians over the $1{,}000$ replicates. Here, $x_2$ is swept across a grid with every other covariate held at
zero. The smooth curve is the truth, and the step functions are the fitted BART
surfaces. The shaded band is the $95\%$ credible interval for
BOPT. The background darkens as the probability that a treatment is missing rises. The left panel shows the full range; the right panel enlarges $0.8 \le x_2 \le 2.4$, where treatments are mostly missing (dotted box on the left).}
\label{fig:surface_sim}
\end{figure}

\section{Simulations Adding  Missing Outcomes and Covariates}
\label{sec:semisyn}

In practice, missing values in the treatment may be accompanied by  missing values in the outcome or covariates. In this section, we illustrate the full capacity of the BOPT algorithm in the presence of missing treatments,  outcomes, and  covariates. 
Section~\ref{sec:semisyn_design}  introduces the data generation model and describes 
the methods used for comparisons with BOPT. We exclude the OMIT methods used in Section \ref{sec:sim}, as they presume 
only treatments  are missing. 
Section~\ref{sec:semisyn_missY} presents the results.

\subsection{Simulation Design}
\label{sec:semisyn_design}

We utilize a 
design in which we (i) use genuine covariates from the MIMIC-IV critical care database \citep{johnson2023mimic, johnson2024mimicv31, pollard2026physionet} and (ii) generate potential outcomes and treatments so that we have true values of $\tau(\bx)$ available. Specifically, MIMIC-IV v3.1 contains de-identified electronic health records from the Beth Israel Deaconess Medical Center (2008--2022). We construct a sepsis cohort using the Angus ICD criterion \citep{angus2001}: a hospitalization is classified as
sepsis if it contains at least one ICD-9/10 code for infection and at least one
code for acute organ dysfunction. We retain adult patients (age $\geq 18$) who stay at the hospital for at least one day. We use the
first ICU stay per patient, yielding a population with 
$N = 8{,}252$ patients' ICU stays. From each stay, we take $p = 11$ covariates including age
(top-coded at 91), sex, emergency admission, Medicare and Medicaid indicators,
mechanical ventilation within 24 hours, vasopressor administration, the Elixhauser comorbidity score \citep{elixhauser1998}, indicators for cancer and renal
failure, and the total number of ICD diagnoses as a severity proxy. The three continuous columns, age, the Elixhauser score and the ICD-diagnosis count,  are standardized over the cohort.

We sample a test set of $n_{\mathrm{test}} = 1{,}000$ patients once and hold it fixed
across every replicate of the simulation study. 
The remaining $7{,}252$
rows form the training pool. In each replication of the simulation, we take a random sample
of $n$
patients from the training pool without replacement; we provide the values of $n$ below when describing the missing data mechanisms.  
Within each replicate, we draw the treatment and then the potential outcomes afresh from
\eqref{eq:ss_w} and \eqref{eq:ss_y}.
Writing $a_i$ for standardized age and $c_i$ for the standardized Elixhauser
score, we simulate data from 
\begin{align}
  w_i \mid \bx_i &\sim \mathrm{Bernoulli}\!\left(\Phi(\alpha_t + 0.35 a_i)\right),
    \label{eq:ss_w} \\
  y_i \mid w_i, \bx_i &\sim \N\!\left(1 + c_i + a_i^2 + \tau(\bx_i) w_i,\;
    \sigma^2\right), \qquad \tau(\bx) = 1 + (\beta_\tau - 1) a^2,
    \label{eq:ss_y}
\end{align}
with $\beta_\tau = 4$, $\sigma = 1$, and $\alpha_t$ calibrated to approximately
$40\%$ treated. 
Thus, replicate-to-replicate variation comes
from three sources: which patients are sampled, the treatment and outcome
draws, and the missingness draws. The function that determines the heterogeneous treatment effect, 
$\tau(\bx) = 1 + (\beta_\tau - 1)a^2$, 
is
the target every method is scored against.

Age in this cohort is left-skewed and top-coded at 91,
so standardized age runs roughly over $(-2.9, 1.6)$ rather than symmetrically
about zero. Since $\tau$ is quadratic in $a$, the high-$\tau$ region is among individuals with young ages specifically. %

We consider three missing data scenarios. The first two, which we call scenario \texttt{s1} and scenario \texttt{s2},  have missing data only in the outcomes and treatments. 
 These scenarios isolate the effect of introducing missing outcomes along with the missing treatments.  The third scenario, which we call scenario \texttt{s3}, has  missingness also in covariates.   Let $v_i$ be the standardized value of $a_i^2$.  In  scenario \texttt{s1} and scenario \texttt{s2}, we randomly sample the missingness indicators in each replicate according to 
\begin{align*}
  \texttt{s1:} \quad
    &\Prb(r_{w,i} = 1) = \Phi(\alpha_{w} + 0.75\,a_i), &
    &\Prb(r_{y,i} = 1) = \Phi(\alpha_{y} + 0.50\,a_i), \\
  \texttt{s2:} \quad
    &\Prb(r_{w,i} = 1) = \Phi(\alpha_{w} - 0.75\,v_i), &
    &\Prb(r_{y,i} = 1) = \Phi(\alpha_{y} - 0.50\,v_i).
\end{align*}
In scenario \texttt{s2}, values are deleted preferentially where $\tau(\bx) = 1 + (\beta_\tau - 1)a^2$ is largest. 
For scenario \texttt{s3}, we combine the mechanisms of scenario \texttt{s1}  with missingness in the Elixhauser score per 
\begin{equation}
 \Prb(r_{x,i} = 1) = \Phi(\alpha_{x} + 0.60 a_i).
  \label{eq:ss_r}
\end{equation}
 The Elixhauser score is the only covariate with missing values. 
 We calibrate the intercepts per replicate so that approximately $30\%$ of values are missing for each incomplete variable. 
 
 We sample $n = 2{,}000$ individuals in scenario \texttt{s1} and scenario \texttt{s2}. In scenario \texttt{s3}, only around $42\%$ of units are complete. The units lost are disproportionately the younger, high-$\tau$ individuals. To ensure more available sample for this group,  we double the training sample to $n = 4{,}000$ in this scenario. In each scenario, we generate $500$ independent replicates.

For comparisons, we  establish oracle estimates by fitting the BART outcome model 
within each replicate 
before deleting any values, running the chain as long as the chain for BOPT.
We estimate a complete case analysis by dropping all rows containing any
missing data. We apply MICE:rf to 
create $M = 20$ completed datasets using the \texttt{mice} package with random-forest
imputation (\texttt{method = "rf"}) for every incomplete variable, namely the
treatment, the outcome and the Elixhauser score, keeping the package defaults of
ten trees per forest and five iterations of the chained-equations cycle. 
Finally, we apply BOPT using
Algorithm~\ref{alg:full}.

\subsection{Results}
\label{sec:semisyn_missY}

\begin{table}[t]
\centering\small
\caption{Results of simulations with missing treatments, outcomes and covariates. Entries under MSE are the mean squared errors for the known $\tau(\bx)$. Entries under Coverage \% are the percentages of $95\%$ intervals that cover the true treatment effects. Results based on $500$ replicates per scenario. Scenarios \texttt{s1} and \texttt{s2} have $w$ and $y$ missing, with the latter targeting missingness in the region of high-$\tau$ values. Scenario \texttt{s3} has $w$, $y$ and the Elixhauser score missing.}
\label{tab:missy}
\begin{tabular}{lrrrrrr}
\toprule
 & \multicolumn{3}{c}{MSE} & \multicolumn{3}{c}{Coverage (\%)} \\
\cmidrule(lr){2-4}\cmidrule(lr){5-7}
Method & \texttt{s1} & \texttt{s2} & \texttt{s3} & \texttt{s1} & \texttt{s2} & \texttt{s3} \\
$n$ & $2{,}000$ & $2{,}000$ & $4{,}000$ & $2{,}000$ & $2{,}000$ & $4{,}000$ \\
\midrule
Oracle:BART            & 0.37 & 0.37 & 0.16 & 88.7 & 88.7 & 85.2 \\
BOPT                   & 2.12 & 3.25 & 1.03 & 90.1 & 89.4 & 88.2 \\
Complete Case          & 7.86 & 8.33 & 9.43 & 78.2 & 76.9 & 75.8 \\
MICE:rf                & 14.41 & 14.21 & 14.14 & 86.4 & 82.2 & 86.8 \\
\bottomrule
\end{tabular}
\end{table}

Table~\ref{tab:missy} reports the MSEs and $95\%$ interval
coverages for $\tau(\bx)$. In scenario \texttt{s1}, BOPT attains an MSE of $2.12$, whereas the MSEs  are much larger for
complete case analysis ($7.86$) and for MICE:rf ($14.41$). Its coverage rate of $90.1\%$ is the
highest among these three methods. 
Oracle:BART, with no missing values, has a much smaller MSE of $0.37$, illustrating the cost to accuracy of the missingness mechanism in this scenario.
In scenario \texttt{s2},  where both missingness mechanisms disproportionately affect the high-$\tau$ region, we see a similar ordering of the MSEs for the three estimation procedures:  $3.25$ for BOPT, $8.33$ for complete case analysis, and $14.21$ for MICE:rf.  These three MSEs are larger than the MSE from scenario \texttt{s1} due to the targeted missingness mechanism.

In scenario \texttt{s3}, 
BOPT attains an MSE of
$1.03$, whereas the MSEs are $9.43$ for complete case analysis and $14.14$ for MICE:rf.  The BOPT 
 coverage rate of $88.2\%$ is  the highest of the three methods and similar to the rate for Oracle:BART. 
MICE:rf attenuates
the effect, resulting in a bias for the average treatment effect of $-1.13$, whereas the biases are 
$-0.78$ for complete case analysis and $-0.14$ for BOPT. 
Among the $500$ replicates of BOPT, the largest value of the MSE 
in \eqref{eq:mse}
is $3.76$, indicating that no replicate produced a large error for BOPT.

\section{Application with the NLSY}
\label{sec:nlsy}

We now illustrate an application of BOPT with a subset of data from the National Longitudinal Survey
of Youth \citep{bls_nlsy79cya}, as analyzed in \citet{mitra2016propensity},
\citet{mitra2023latent} and \citet{feldman2025omit}. We  investigate the
causal effect of family income on the child's Peabody Individual Achievement Test
mathematics scores (PIAT-M; \citealp{dunn1970piat}); however, unlike the analyses by these other authors, we emphasize
detecting heterogeneous treatment effects.

We consider a subset of covariates including the child's sex, race and birth
weight; an indicator of whether the child was breastfed; and the mother's Armed Forces Qualification Test (AFQT)
percentile, her age at the child's birth, and an indicator of any college
education. The AFQT is a test of verbal and mathematical skills,
formed from subtests of the Armed Services Vocational Aptitude Battery that
the mothers took as NLSY79 respondents in 1980 and is widely used as a
measure of cognitive ability. The response variable 
PIAT-M score
is  age-normed to a mean of $100$ and
standard deviation of $15$, taken from each child's first valid assessment
across the biennial rounds from 1986 to 2014. The treatment is an indicator
that total net family income in the calendar year of the child's birth exceeded
the empirical 75th percentile of the cohort. In contrast with
\citet{feldman2025omit}, we do not exclude children with missing outcomes or
covariates; hence, our sample size is roughly fivefold at $n = 11{,}551$.
Table~\ref{tab:nlsy_miss} summarizes the marginal missingness rates of the 
variables. The rates for the covariates range from under $0.1\%$ to 
$10.5\%$, whereas the rates for the treatment and the outcome exceed 
$20\%$. Only $52.6\%$ of children are fully observed on every variable, so a
complete-case analysis discards nearly half the cohort.

\begin{table}[t]
\centering
\small
\caption{Missingness in the NLSY analytic sample, $n = 11{,}551$ children.}
\label{tab:nlsy_miss}
\begin{tabular}{lr}
\toprule
Variable & \% missing \\
\midrule
Treatment (family income indicator) & 25.3 \\
Outcome (PIAT-M)                    & 20.1 \\
Birth weight                        & 10.5 \\
Breastfed                           & 6.1 \\
Mother's AFQT                       & 5.2 \\
Mother any college                  & 0.1 \\
Child's sex & $<0.1$ \\
Child's race, mother's age at birth & $0.0$ \\
\midrule
Complete on every variable          & 52.6 \\
\bottomrule
\end{tabular}
\end{table}

We assume that treatment is missing under the ICIN mechanism of Section~\ref{sec:missingness_models}, as $1{,}135$ of the $2{,}927$ children with a missing treatment also have a missing outcome or covariate. We support this assumption with the following justification. First, income nonresponse is strongly predicted by the observed
covariates. In a logistic regression of the missingness indicator, the mother's
age at the child's birth has a Wald statistic of $-14.6$, and the mother's AFQT percentile has a Wald statistic of $-5.5$.  Birth weight and race also have large Wald statistics. 
Nonresponse is 
concentrated among
younger, lower-AFQT mothers. Second,
adding the child's PIAT-M score to that regression does not improve its predictive power significantly conditional on the covariates, as 
the likelihood ratio test p-value is $0.53$. Evidently, the outcome
carries little additional information about whether the treatment is
recorded. Of course, the ICIN assumption is not testable from observed data, and families who decline to report income may differ in ways these covariates do not capture.

Accordingly, as in Section~\ref{sec:missingness_models}, we include probit models for the missingness indicators of the treatment, the outcome, birth weight, breastfeeding and the mother's AFQT percentile  in BOPT. Each indicator model depends on all other study variables except the one whose missingness it describes. We do not bother estimating models for the missingness indicators for sex and mother's college, which have only $2$ and $8$ missing values.  We note that analyses excluding all the models for missingness indicators gave very similar results.

 We run BOPT  for $3{,}000$ iterations following a $1{,}000$ burn-in run using $200$ trees, drawing
the missing covariates, outcomes and treatments within the sampler.
We estimate CATEs  for the $9{,}597$ children whose covariates are fully
observed for each method, so that the methods target a common estimand. Diagnostic checks of the imputations against the observed data do not suggest any obvious problems with the imputation model.  The diagnostics are presented in Appendix~\ref{app:diagnostics}.
Appendix~\ref{app:mcmc} presents MCMC diagnostics for the sampler.  We also estimate a complete case analysis  
on $6{,}081$ children, and we apply MICE:rf
using all observations in the dataset.

BOPT estimates that top-quartile family income at birth
is associated with an increase in the
PIAT-M standard score of $2.50$ points on average with a $95\%$ interval  of $(1.28,
3.71)$. The analysis from MICE:rf estimates an %
increase of $2.41$ with a 95\% interval of $(1.29, 3.52)$. Evidently, the two imputation methods offer similar findings.
In contrast, the complete case analysis estimates an increase of $1.71$ with a 95\% interval of $(0.56, 2.87)$, roughly $0.7$ to $0.8$ points
smaller than either method that uses the incomplete data. This difference 
reflects the fact that nonresponse is concentrated among the more disadvantaged families. 

\begin{figure}[t]
\centering
\includegraphics[width=0.85\textwidth]{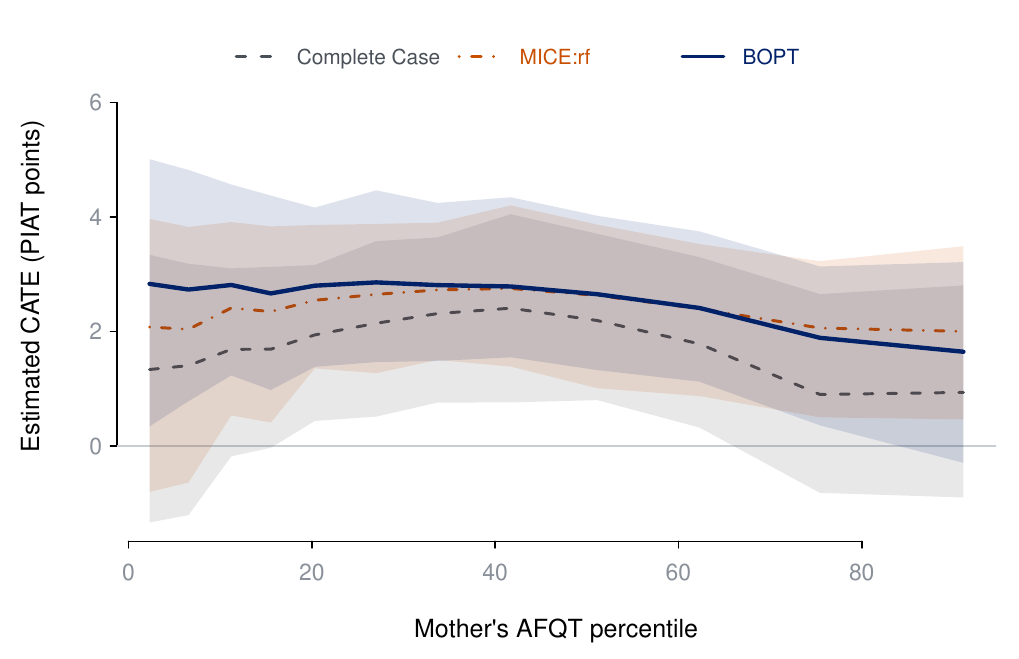}
\caption{Estimated conditional average treatment effect against the mother's
AFQT percentile with pointwise $95\%$ posterior intervals for the binned
mean.}
\label{fig:nlsy_afqt}
\end{figure}

Figure~\ref{fig:nlsy_afqt} plots the estimated conditional effect against 
mother's AFQT percentile, the covariate most strongly associated with the
child's PIAT-M score. All three methods trace a similar shape. The complete case
curve lies below the other two across the range, mirroring the difference in
the average effects. The pointwise intervals are wide enough, however, that the
apparent curvature is not resolved: a bin of roughly $800$ children carries a
posterior standard deviation near $0.8$, so the variation of about $1.2$ points
across the AFQT range sits 
inside the uncertainty band. We therefore do
not find sufficient evidence to claim a substantial effect modification by maternal AFQT. 

\begin{figure}[t]
\centering
\includegraphics[width=0.78\textwidth]{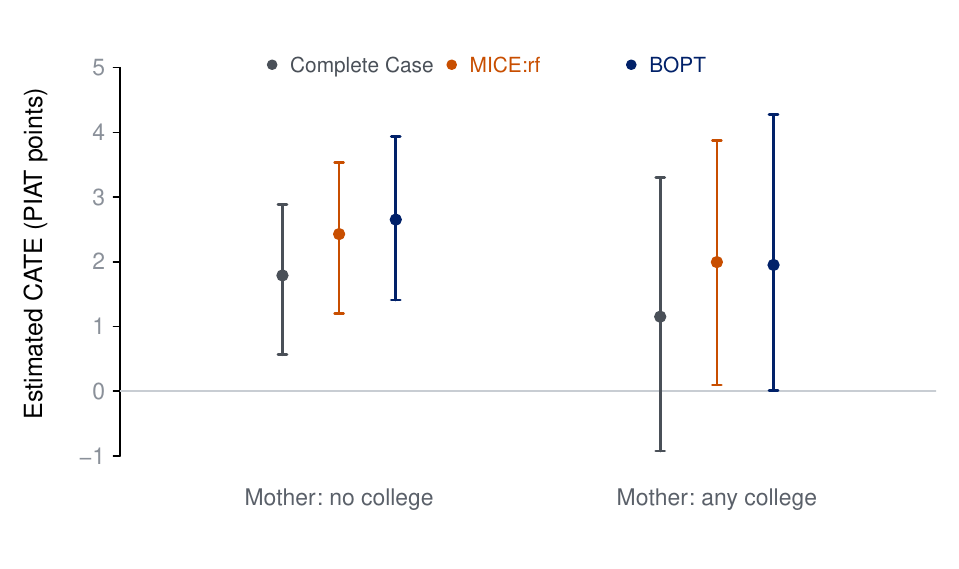}
\caption{Point and 95\% posterior interval estimates of the conditional average treatment effect by whether the child's mother has any college education.}
\label{fig:nlsy_college}
\end{figure}

Figure~\ref{fig:nlsy_college} displays the estimated treatment effect by whether the child's mother has any college education. Under BOPT, the estimated effect is $2.65$ ($95\%$ interval $1.41$ to $3.93$) for the $8{,}625$ children whose mothers have no college education and $1.95$ ($0.01$ to $4.27$) for the $972$ children whose mothers do. The difference of $-0.70$ has a posterior standard deviation of $1.15$, so the data do not resolve it. The corresponding differences are $-0.43$ under MICE:rf and $-0.64$ under the complete case analysis. Appendix~\ref{app:heterogeneity} reports the same kind of contrast for five other covariates; none is clearly different from zero.

\section{Summary}
\label{sec:discussion}

In this article, we present BOPT, a Bayesian model and associated Gibbs sampler for estimating heterogeneous treatment effects in the presence of missing data in the treatments, outcomes, and covariates. In simulation studies ranging from having just missing treatments to having missingness in all types of variables, BOPT can outperform complete case analysis and default applications of multiple imputation methods. In an analysis of the effect of income on mathematics scores, we find that being in the top quartile of incomes is associated with an average increase of $2.50$ points of the PIAT-M score, with little evidence that the effect varies with the other covariates we examined.

\section*{Code and Data Availability}
R code for the simulations, the semi-synthetic study and the NLSY analysis is available at \url{https://github.com/joshlim789/bopt}. The NLSY79 and NLSY79 Child and Young Adult files are public-use data \citep{bls_nlsy79cya}. MIMIC-IV is available to credentialed users through PhysioNet \citep{johnson2024mimicv31}; the repository contains code but no MIMIC-IV data.

\appendix

\section{Initialization}
\label{app:init}

This appendix compares the 
MCMC initialization strategy of
Section~\ref{sec:init} with a cold start in the context of the simulation study of
Section~\ref{sec:sim}. The cold start draws each missing treatment from the
estimated propensity score model, $t_i^{*(0)} \sim \mathrm{Bernoulli}(\hat e_i)$,
without using the outcome. 
We call a
replicate rogue for a given chain when that chain's MSE exceeds ten times the
Oracle:BART MSE on the same replicate.
We also examine two alternatives for starting values to facilitate comparisons. The first alternative, which we call the warm start, initializes every missing value at its true value: the missing treatments start at their true values, and the probit regression 
coefficients and the BART burn-in use the complete treatment vector. The warm
start is infeasible in practice and serves as a benchmark for the best
possible start. The second alternative is a cold start with each $\hat q_i$ clipped to
$[0.05, 0.95]$ at every sweep, so that no imputed treatment can become fixed
at $0$ or $1$.

\begin{table}[t]
\centering
\small
\caption{Characteristics of MCMC chains under different initializations of BOPT using the simulation study of
Section~\ref{sec:sim}. The warm start and the clipped sampler are diagnostic
variants. The results under ``All'' include the first $1{,}000$ runs.  The results under ``Clean'' include the first $1{,}000$ runs where the MCMC chain did not go rogue. MSE is mean $\pm$
2 Monte Carlo standard errors; coverage is in percent.}
\label{tab:init}
\begin{tabular}{lrcccc}
\toprule
 & & \multicolumn{2}{c}{All} & \multicolumn{2}{c}{Clean} \\
\cmidrule(lr){3-4}\cmidrule(lr){5-6}
Initialization & \# Rogue replicates & MSE & Cov.\ (\%) & MSE & Cov.\ (\%) \\
\midrule
Cold start & $57$ ($5.7\%$) & $4.15 \pm 0.49$ & $94.8$ & $2.33 \pm 0.10$ & $95.1$ \\
Section \ref{sec:init} start & $11$ ($1.1\%$) & $2.54 \pm 0.16$ & $95.1$ & $2.30 \pm 0.06$ & $95.1$ \\
Warm start at truth          & $0$ ($0.0\%$) & $2.14 \pm 0.05$ & $95.1$ & $2.14 \pm 0.05$ & $95.1$ \\
Cold start with $\hat q_i$ clipped & $6$ ($0.6\%$) & $5.02 \pm 0.16$ & $92.9$ & $4.89 \pm 0.12$ & $92.9$ \\
\bottomrule
\end{tabular}
\end{table}

Table~\ref{tab:init} shows that the difference between the cold start and the Section~\ref{sec:init} start 
lies almost entirely in the rogue replicates. Excluding those runs, the two initialization strategies result in similar MSEs of $2.33$ and $2.30$, with identical coverage rates. The MSEs for rogue replicates are large, with a median of about $18$ times the oracle's MSE.
The problem is that the rogue chains settle in local modes in which the estimated effects are shrunk to zero.
The initialization of Section \ref{sec:init} 
cuts the number of rogue runs from $5.7\%$ to $1.1\%$ and the overall MSE from $4.15$ to $2.54$.

The 
initialization strategy of Section \ref{sec:init}
does not remove the problem of settling in local modes entirely.
This initialization 
can occasionally commit to
a poor configuration.
Because a rogue chain can keep reassigning treatments, the treated count and flip rate of
Figure~\ref{fig:diag_trace} do not necessarily reveal the problem. As a diagnostic, we run MCMC chains using the cold start and the Section \ref{sec:init} initialization in any replicate, and compute the Gelman--Rubin statistic $\hat R$ \citep{gelman1992} for the test-set average of the estimated CATE across the two chains. In the simulation, $\hat R > 1.1$ on $123$ replicates, which include $65$ of the $66$ replicates on which either chain goes rogue. The one it misses has both chains rogue and in agreement. Any threshold between $1.1$ and $2$ flags the same $65$; higher thresholds only reduce false alarms, from $58$ at $1.1$ to $4$ at $2$. We therefore recommend running MCMC samplers using both initializations and comparing them. When  $\hat R$ is large, the analyst should consider a different initialization or, at minimum, running the chain for much longer in hopes of escaping the local mode. 
Interestingly, in $62$ of the $64$ flagged replicates on which exactly one chain goes rogue, the chain with the smaller posterior mean of $\sigma$ is the non-rogue one. 

The warm start produces
no rogue replicates, and its MSE of $2.14$ is close to the $2.11$ of Oracle:BART, the same
sampler run with every treatment observed. The model is therefore not the issue: started near the truth, the chain explores that high mass region and matches Oracle:BART. The rogue replicates are a mixing failure, a chain that settles in a poorer mode and does not leave it within the run, so where the chain starts matters.  Clipping $\hat q_i$ prevents most
rogue replicates, with six rogue replicates against $57$, but at a cost on
every replicate. The MSE on the clean replicates rises to $4.89$ against $2.33$
for the unclipped cold start, and coverage falls to $92.9\%$. Bounding
$\hat q_i$ away from $0$ and $1$ keeps imputing the wrong treatment at least
$5\%$ of the time for units whose treatment the outcome all but determines,
and the clipped chain no longer targets the posterior. We therefore do not recommend implementing clipping throughout the sampler; rather, we use it only for initializing the probabilities  as described in Section~\ref{sec:init}.

\section{Imputation diagnostics}
\label{app:diagnostics}

We check the BOPT imputations from the NLSY analysis of
Section~\ref{sec:nlsy} in two ways. Following \citet{abayomi2008diagnostics}, 
we compare imputed values with observed ones, and we check whether the model
that generated the imputations can reproduce the observed data.

Under ICIN, imputed and observed values need not have the same empirical marginal
distribution. For example, among cases with missing $w_i$, the posterior mean of the percentage of treated cases is 18\%, 
whereas 25\% of the cases with $w_i$ observed  are treated. These discrepancies arise in part because missingness in treatment can depend on the covariates. We therefore compare the observed and imputed treated rates within octiles of representative propensity values
in Table~\ref{tab:strata}. Here, the representative propensity score for any child $i$ 
is $\Phi(\tilde\bx_i^\top \bar\bbeta)$, where $\bar\bbeta$ is the posterior mean of the probit coefficients and $\tilde\bx_i$ is $\bx_i$ with each missing covariate replaced by the posterior mean of its imputations. The octiles are taken over all $11{,}551$ children. As evident in Table~\ref{tab:strata}, the imputed and observed treated rates agree closely within these strata.

\begin{table}[t]
\centering
\small
\caption{Observed and imputed treatment rates within octiles of a representative 
propensity score. $n_{\text{obs}}$ and $n_{\text{imp}}$ count children whose
treatment was observed and imputed, respectively.}
\label{tab:strata}
\begin{tabular}{crrrrrr}
\toprule
Stratum & $e(\bx)$ range & $n_{\text{obs}}$ & $n_{\text{imp}}$ &
Observed & Imputed \\
\midrule
1 & $0.000$--$0.012$ & 747 & 697 & 0.008 & 0.006 \\
2 & $0.012$--$0.033$ & 1017 & 427 & 0.030 & 0.021 \\
3 & $0.033$--$0.068$ & 1097 & 347 & 0.042 & 0.046 \\
4 & $0.068$--$0.126$ & 1128 & 316 & 0.095 & 0.089 \\
5 & $0.126$--$0.221$ & 1156 & 287 & 0.155 & 0.162 \\
6 & $0.221$--$0.369$ & 1168 & 276 & 0.284 & 0.267 \\
7 & $0.369$--$0.590$ & 1169 & 275 & 0.511 & 0.453 \\
8 & $0.591$--$0.994$ & 1142 & 302 & 0.751 & 0.739 \\
\bottomrule
\end{tabular}
\end{table}

\begin{figure}[t]
\centering
\includegraphics[width=0.88\textwidth]{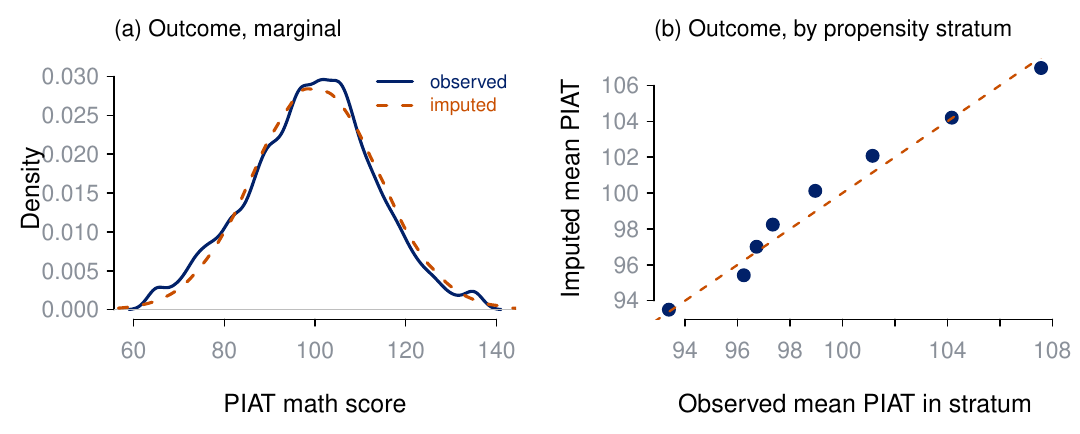}
\caption{Imputed and observed PIAT-M scores, marginally (left) and within
the propensity score octiles of Table~\ref{tab:strata} (right).}
\label{fig:diag_marginal}
\end{figure}

Figure~\ref{fig:diag_marginal}
shows that the empirical distributions of the imputed PIAT-M scores also match those of the observed values, both marginally
and within these propensity score strata.   
Pooled over the $2{,}319$ missing outcomes and the $200$ retained draws, the imputed outcomes have mean $100.23$ and standard deviation $13.91$, whereas the observed outcomes have mean $99.33$ and standard deviation $13.90$. 
Within each propensity octile, the average of the posterior means of the imputed outcomes differs from the average observed outcome by at most $1.16$ points.

\begin{figure}[t]
\centering
\includegraphics[width=0.88\textwidth]{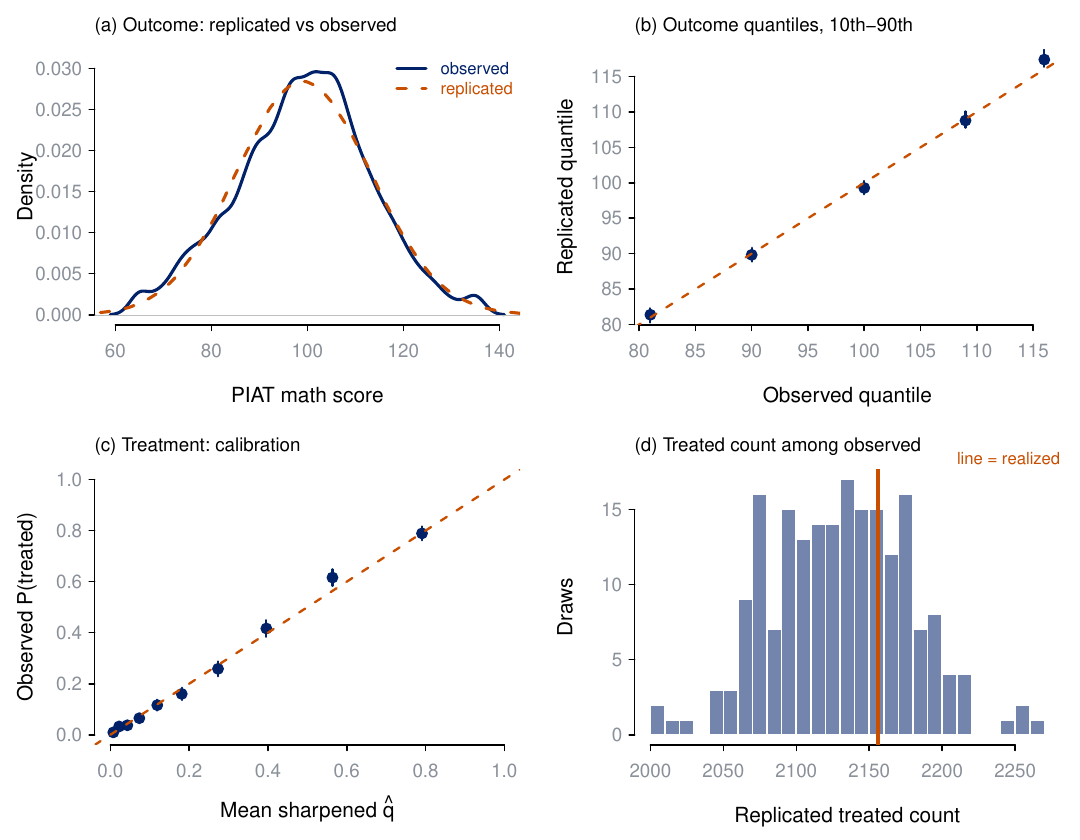}
\caption{Posterior predictive checks on observed data. Top: the outcome,
compared by density and by quantile. Bottom: the treatment, by calibration of
the sharpened imputation probability and by replicated count.}
\label{fig:diag_ppc}
\end{figure}

Figure~\ref{fig:diag_ppc} displays the similarities between the empirical distributions of observed values of PIAT-M and posterior predictive draws of those values.
At each retained
sweep we draw $y^{\text{rep}}_i \sim \N(\mu_{w_i}(\bx_i), \sigma^2)$ for every
unit with an observed outcome.
The replicates have
mean $99.34$ and standard deviation $14.03$, against $99.33$ and $13.90$ for the
observed values. The largest gap across the 10th to 90th percentiles is $1.39$
points, about a tenth of a standard deviation.

Figure~\ref{fig:diag_ppc} also displays the
probability, 
\begin{equation}
  \hat q_i \;=\;
  \frac{\phi(y_i; \mu_1(\bx_i), \sigma)\,\Phi(\bx_i^\top\beta)}
       {\phi(y_i; \mu_1(\bx_i), \sigma)\,\Phi(\bx_i^\top\beta)
        + \phi(y_i; \mu_0(\bx_i), \sigma)\,\Phi(-\bx_i^\top\beta)},
\end{equation}
for units whose treatment is observed.
Its value can be compared against empirical percentages of treated cases.
For example, among units whose $\hat q_i$ is near $0.3$, about $30\%$ of them should be treated. Grouping those units into deciles of
$\hat q$,
the mean $\hat q$ and the realized treated rate differ by $0.014$ on average, across the full range from near zero to $0.8$.
Replicating the treatment assignments outright gives $2{,}130$ treated units,
with $95\%$ interval $(2{,}048,\ 2{,}219)$, against $2{,}156$ realized. 

\section{MCMC Diagnostics}
\label{app:mcmc}

\begin{figure}[t]
\centering
\includegraphics[width=0.92\textwidth]{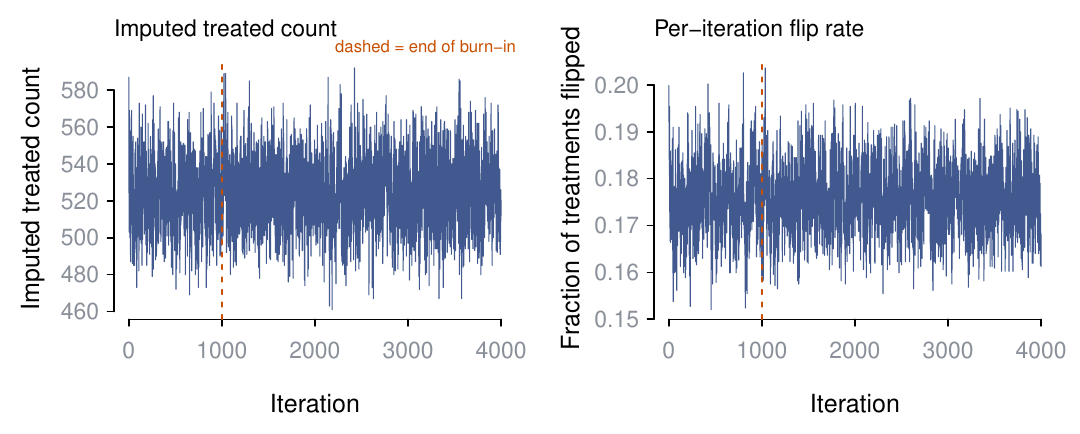}
\caption{Imputed treated count (left) and per-iteration flip rate (right).
The dashed line marks the end of burn-in.}
\label{fig:diag_trace}
\end{figure}

In this section, we report on MCMC diagnostics of the BOPT model for the NLSY analysis. 
Figure~\ref{fig:diag_trace} traces the number of imputed treatments set to one and the fraction of imputed treatments that change between successive iterations.

The trace plot for the imputed treated counts shows that the sampler reassigns the imputed treatments over the sweeps. The trace plot oscillates over roughly $460$ to $590$ treated children across the whole run with no drift, with a posterior standard deviation of $19.2$. The rate of changes across iterations holds near $0.176$
and does not  decay toward zero. The Metropolis--Hastings step for the
continuous covariate blocks accepts at $0.813$, and the step for the missing outcomes accepts at $0.98$. 

\clearpage
\section{Heterogeneity across covariates}
\label{app:heterogeneity}

For each of the six covariates, Table~\ref{tab:nlsy_contrasts} reports the posterior distribution from BOPT of the difference between the average estimated CATEs of two groups of the $9{,}597$ children in the estimation sample: the top versus the bottom quintile for continuous covariates, and the two levels for binary ones. Each contrast is computed within each posterior draw, so its posterior standard deviation accounts for the dependence between the two group averages. The last column is the posterior probability that the contrast has the same sign as its estimate. No probability exceeds $0.79$, so we find no clear evidence of effect modification by these covariates.

\begin{table}[h]
\centering\small
\caption{BOPT posterior contrasts of the estimated CATE between groups of children in the NLSY analysis.}
\label{tab:nlsy_contrasts}
\begin{tabular}{lrrr}
\toprule
Contrast & Estimate & Posterior SD & $\Pr(\text{same sign})$ \\
\midrule
AFQT, top vs bottom quintile & $-0.92$ & 1.12 & 0.79 \\
Mother's age, top vs bottom Q & $+0.50$ & 1.26 & 0.56 \\
Birth weight, top vs bottom Q & $-0.42$ & 0.69 & 0.72 \\
Male vs female & $-0.03$ & 0.56 & 0.52 \\
Mother college vs not & $-0.70$ & 1.15 & 0.72 \\
Breastfed vs not & $+0.13$ & 0.76 & 0.56 \\
\bottomrule
\end{tabular}
 \end{table}

\clearpage
\bibliographystyle{apalike}
\bibliography{references}

\end{document}